\documentclass[conference]{IEEEtran}
\usepackage{amsmath,amsfonts,amssymb}
\usepackage{array}
\usepackage{textcomp}
\usepackage{stfloats}
\usepackage{tabularx}
\usepackage{xcolor}
\usepackage{booktabs}
\usepackage{url}
\usepackage{graphicx}
\usepackage[caption=false,font=footnotesize,farskip=0pt,captionskip=2pt]{subfig}
\usepackage{multirow}
\usepackage{balance}

\usepackage{acronym}
\input{AcronymsListFinal}
\acrodef{AHRS}[AHRS]{attitude and heading reference system}
\acrodef{NEES}[NEES]{normalized estimation error squared}
\acrodef{CDF}[CDF]{cumulative distribution function}
\acrodef{RMS}[RMS]{root-mean-square}
\acrodef{GPS}[GPS]{global positioning system}
\acresetall

\begin{document}

\title{Uncertainty-Weighted AoA Localization for UAV Swarms under Spatially Heterogeneous Turbulence}

\author{
\IEEEauthorblockN{\normalsize Ahsan Javed, Muhammad Hamza Jehangir, Ahmed Naeem, Syed Ali Hassan,~\textit{Senior Member, IEEE}}
\IEEEauthorblockA{\small National University of Sciences and Technology, Islamabad, Pakistan\\
\{ajaved.bee23seecs, mjehangir.bee23seecs, ahmed.naeem, ali.hassan\}@seecs.edu.pk}}
\maketitle

\begin{abstract}
\Ac{AoA} localization by \ac{UAV} swarms assumes that each vehicle knows its own position and antenna orientation. In real flight, spatially heterogeneous turbulence pushes each \ac{UAV} off its planned position and tilts its antenna by a different amount, so every vehicle reports a differently biased bearing. Because these biases differ across the swarm, fusing more bearings does not cancel them. As a result, the target estimate degrades and the swarm misjudges its own angle diversity. This paper presents a wind-aware localization and repositioning framework under altitude-dependent, spatially correlated Dryden turbulence. An ensemble hybrid \ac{EKFf}-\ac{LSTM} estimator compensates each vehicle's drift and provides calibrated position and attitude uncertainties. These uncertainties weight the bearings of a \ac{PSOMP} tracker and define an effective angle diversity that drives a wind-aware trigger and a \ac{MPCtrl}-\ac{MAPPO} controller. In simulations, the framework substantially reduces the localization error compared with a \ac{GPS}-based swarm in the same wind and improves estimator consistency. The gain holds at all tested turbulence intensities.
\end{abstract}

\acresetall

\section{Introduction}
\label{sec:introduction}

\Ac{UAV} swarms extend wireless sensing beyond a single platform \cite{zeng2019accessing}, and integrated sensing and communication makes passive target localization a native swarm function \cite{liu2022isac}. With \ac{AoA} measurements, the accuracy of the fused estimate is governed by the angular spread of the bearings around the target \cite{bishop2010optimality}; a moving target erodes this spread, so the swarm monitors its angle diversity and repositions before it falls below a threshold.

Bearing-only estimators treat the sensor positions and boresight orientations as known \cite{dogancay2005tls}, which a multirotor \ac{UAV} in wind cannot guarantee. Gusts push the vehicle away from its commanded position and tilt and rotate its airframe \cite{abichandani2020wind,azid2023precise}, so the measured bearing contains a drift-induced and an attitude-induced bias in addition to the sensing noise. In a swarm, turbulence depends on altitude \cite{milf8785c} and decorrelates with distance, so the biases differ from \ac{UAV} to \ac{UAV} and do not average out in the fusion.

Our earlier work compensated the Dryden-driven drift and attitude of a single \ac{UAV} with a hybrid \ac{EKFf} and \ac{LSTM} estimator \cite{javed2026joint}. For drone teams, \ac{MAPPO} has been used to learn formations that track a target by triangulation \cite{gavin2024triangulation}. This paper addresses a swarm whose members see different wind, with three contributions:
\begin{itemize}
\item We model a swarm in spatially correlated, altitude-dependent Dryden turbulence and show how each \ac{UAV}'s drift and boresight rotation produce bearing biases that differ across the formation.
\item We upgrade the hybrid \ac{EKFf}-\ac{LSTM} with a deep ensemble and a turbulence-scheduled gain, calibrate its position and attitude uncertainty on held-out data, and turn it into per-\ac{UAV} bearing weights for \ac{PSOMP} and a wind-aware effective angle diversity.
\item We make the repositioning loop wind-aware, with a trigger on the effective diversity and a \ac{MPCtrl}-\ac{MAPPO} controller that scores formations by their forecast effective diversity and inflates its separation margin.
\end{itemize}

\section{System Model}
\label{sec:system_model}

This section models the swarm geometry, the spatially varying wind and the resulting bearing errors.

\subsection{Swarm, Target and Angle Diversity}

\begin{figure}[!t]
    \centering
    \includegraphics[width=1\columnwidth]{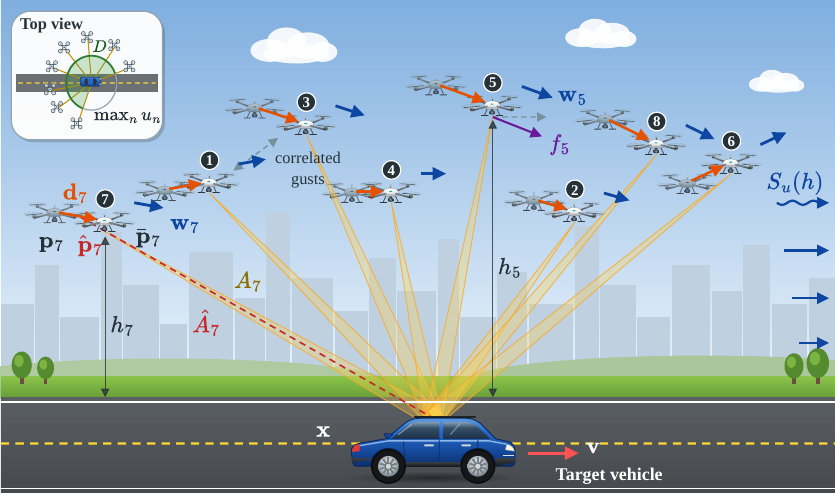}
    \caption{System model of eight UAVs under spatially heterogeneous turbulence.}
    \label{fig:system_model}
\end{figure}
As shown in Fig.~\ref{fig:system_model}, $N$ \acp{UAV}, indexed by $i\in\{1,\ldots,N\}$, fly at fixed altitudes $h_i$ and track a ground target. At time step $k$ of duration $T_s$, the controller commands horizontal slot $\mathbf p_i[k]$, while wind drift $\mathbf d_i[k]$ gives the actual position $\bar{\mathbf p}_i[k]=\mathbf p_i[k]+[\mathbf d_i[k]]_{1:2}$, with $[\cdot]_{1:2}$ its horizontal part. The target state is $(\mathbf x[k],\mathbf v)$, with horizontal position $\mathbf x[k]=[x_1[k],x_2[k]]^{\mathsf T}$ and constant velocity $\mathbf v=[v_1,v_2]^{\mathsf T}$, and $r_i[k]=\|\mathbf x[k]-\bar{\mathbf p}_i[k]\|$ is its horizontal range from \ac{UAV} $i$. Its true bearing is
\begin{equation}
 A_i[k]=\operatorname{atan2}\!\big(x_2[k]-\bar p_{i,2}[k],\,x_1[k]-\bar p_{i,1}[k]\big).
 \label{eq:bearing}
\end{equation}
Sort the wrapped bearings as $A_{(1)},\ldots,A_{(N)}$ and let $u_n$ denote their consecutive circular gaps. The swarm angle diversity is
\begin{equation}
 D[k]=360^\circ-\max_{n}u_n[k].
 \label{eq:diversity}
\end{equation}
As $D$ shrinks, localization degrades \cite{bishop2010optimality}; the swarm targets $D_{\mathrm{opt}}=120^\circ$, maintains $D\geq D_{\mathrm{th}}=40^\circ$, and caps the diversity reward at $D_{\mathrm{cap}}$.

\subsection{Spatially Heterogeneous Dryden Turbulence}

For \ac{UAV} $i$, translational gusts $\mathbf w_i=[w_{u,i},w_{v,i},w_{w,i}]^{\mathsf T}$ and angular rates $\mathbf Y_i=[p_{g,i},q_{g,i},r_{g,i}]^{\mathsf T}$ follow the low-altitude Dryden model \cite{milf8785c}. Given the reference wind speed $W_{20}$ at a height of $20$~ft and the vertical gust intensity $S_w=0.1W_{20}$, the altitude-dependent scale lengths and intensities are
\begin{equation}
\begin{aligned}
 L_{u,i}&=\frac{h_i}{(0.177+0.000823h_i)^{1.2}},\ \,
 L_{v,i}=\frac{L_{u,i}}{2},\ \, L_{w,i}=\frac{h_i}{2},\\
 S_{u,i}&=S_u(h_i)=S_{v,i}=\frac{S_w}{(0.177+0.000823h_i)^{0.4}}.
\end{aligned}
\label{eq:dryden_params}
\end{equation}
With nominal airspeed $V_a$ and Laplace variable $s$, the gust shaping filters are
\begin{equation}
\begin{aligned}
 G_{u,i}(s)&=S_{u,i}\sqrt{\frac{2L_{u,i}}{\pi V_a}}\,\frac{1}{1+\frac{L_{u,i}}{V_a}s},\\
 G_{v,i}(s)&=S_{v,i}\sqrt{\frac{2L_{v,i}}{\pi V_a}}\,
 \frac{1+\frac{2\sqrt3L_{v,i}}{V_a}s}{\big(1+\frac{2L_{v,i}}{V_a}s\big)^2},
\end{aligned}
\label{eq:dryden_tf}
\end{equation}
and $G_{w,i}(s)$ follows from $G_{v,i}(s)$ with $(S_w,L_{w,i})$ in place of $(S_{v,i},L_{v,i})$. The angular rates come from the first-order rate filters of \cite{milf8785c}, driven by the same noises as $G_{w,i}$ and $G_{v,i}$ and parameterized by the vehicle reference span $b_v$.

To represent spatially correlated turbulence, a Cholesky factor imposes on the driving noises of \acp{UAV} $i$ and $i'$ the correlation $\exp(-\|\mathbf q_i-\mathbf q_{i'}\|/\bar L_u)$ for the horizontal and $\exp(-\|\mathbf q_i-\mathbf q_{i'}\|/\bar L_w)$ for the vertical components, where $\mathbf q_i$ is the three-dimensional position of \ac{UAV} $i$ and $\bar L_u$, $\bar L_w$ are the swarm averages of $L_{u,i}$, $L_{w,i}$.

\subsection{Wind Drift and Attitude}

Following \cite{javed2026joint}, with time constants $T_{xy},T_z$, gust gains $k_x,k_y,k_z$ and position decay rate $q_d$, define $a_{xy}=e^{-T_s/T_{xy}}$, $a_z=e^{-T_s/T_z}$, $\mathbf A_y=\operatorname{diag}(a_{xy},a_{xy},a_z)$, and $\mathbf B_y=\operatorname{diag}(T_{xy}(1-a_{xy})k_x,T_{xy}(1-a_{xy})k_y,T_z(1-a_z)k_z)$. With $a_d=e^{-q_dT_s}$ and $b_d=(1-a_d)/q_d$, the residual velocity $\mathbf y_i$ and drift $\mathbf d_i$ evolve as
\begin{equation}
\begin{aligned}
 \mathbf y_i[k+1]&=\mathbf A_y\mathbf y_i[k]+\mathbf B_y\mathbf w_i[k],\\
 \mathbf d_i[k+1]&=a_d\mathbf d_i[k]+b_d\big(\mathbf y_i[k+1]+\mathbf u_i[k]\big),\\
 \mathbf u_i[k]&=-k_h\hat{\mathbf d}_i[k],
\end{aligned}
\label{eq:drift}
\end{equation}
where $\mathbf u_i$ is the hold input, $k_h$ is the hold gain and $\hat{\mathbf d}_i$ is the drift estimate obtained in Section~\ref{sec:proposed}.

The turbulence rates also perturb the roll $U^{\mathrm r}_i$, pitch $U^{\mathrm p}_i$ and yaw $U^{\mathrm y}_i$. With gravity $g_0$, gains $k_{\mathrm r},k_{\mathrm p}$, commands $U^{\mathrm r}_{c,i}=\arctan(k_{\mathrm r} w_{v,i}/g_0)$ and $U^{\mathrm p}_{c,i}=\arctan(k_{\mathrm p} w_{w,i}/g_0)$, and $a_j=e^{-T_s/T_j}$, $c_j=T_j(1-a_j)k_g$, with attitude time constant $T_j$ and rate gain $k_g$, for $j\in\{\mathrm r,\mathrm p,\mathrm y\}$, attitude evolves as
\begin{equation}
\begin{aligned}
 U^{\mathrm r}_i[k+1]&=a_{\mathrm r}U^{\mathrm r}_i[k]+(1-a_{\mathrm r})U^{\mathrm r}_{c,i}[k]+c_{\mathrm r} p_{g,i}[k],\\
 U^{\mathrm p}_i[k+1]&=a_{\mathrm p}U^{\mathrm p}_i[k]+(1-a_{\mathrm p})U^{\mathrm p}_{c,i}[k]+c_{\mathrm p} q_{g,i}[k],\\
 U^{\mathrm y}_i[k+1]&=a_{\mathrm y}U^{\mathrm y}_i[k]+c_{\mathrm y} r_{g,i}[k].
\end{aligned}
\label{eq:attitude}
\end{equation}
Using $\mathbf R_i=\mathbf R_z(U^{\mathrm y}_i)\mathbf R_y(U^{\mathrm p}_i)\mathbf R_x(U^{\mathrm r}_i)$, where $\mathbf R_x,\mathbf R_y,\mathbf R_z$ are the elementary rotation matrices, and the boresight vector $\mathbf e_1=[1,0,0]^{\mathsf T}$, the horizontal boresight rotation is
\begin{equation}
 f_i[k]=\operatorname{atan2}\!\big([\mathbf R_i[k]\mathbf e_1]_2,\,[\mathbf R_i[k]\mathbf e_1]_1\big).
 \label{eq:boresight}
\end{equation}
The \ac{AHRS} provides its estimate $\hat f_i$ with the lag fraction $y_L$ and the noise $n_{f,i}\sim\mathcal N(0,S_{\mathrm{AHRS}}^2)$ \cite{javed2026joint},
\begin{equation}
 \hat f_i[k]=f_i[k]-y_L\big(f_i[k]-f_i[k-1]\big)+n_{f,i}[k].
 \label{eq:ahrs}
\end{equation}

\subsection{AoA Measurement and Wind-Induced Bearing Error}

The range and diversity deficit determine the geometry degradation $Q_g$ through the mean horizontal range $\bar r[k]=\frac{1}{N}\sum_{i=1}^{N}r_i[k]$, the reference range $r_0=100$~m and the weights $Q_r,Q_D$:
\begin{equation}
 Q_g[k]=\Big(1+Q_r\frac{\bar r[k]}{r_0}\Big)
 \Big(1+Q_D\max\Big\{0,\frac{D_{\mathrm{opt}}-D[k]}{D_{\mathrm{opt}}}\Big\}\Big).
 \label{eq:geometry_degradation}
\end{equation}
The \ac{AoA} link of \ac{UAV} $i$ undergoes Rician fading with factor $K_R[k]=\max\{K_{\mathrm{LOS}}/Q_g[k],K_{\min}\}$, with nominal factor $K_{\mathrm{LOS}}$ and floor $K_{\min}$. With the unit-power Rician gain $F_i[k]$ of factor $K_R[k]$, the concentration $P_0$ that yields the nominal noise standard deviation $S_0$ in \eqref{eq:circ_std} and the floor $P_{\min}$, the bearing noise $n_{z,i}$ is von Mises distributed \cite{mardia2000directional} with concentration $P_i=\max\{P_0F_i^2/Q_g,P_{\min}\}$. With the modified Bessel functions $I_0,I_1$ of the first kind, its circular standard deviation is
\begin{equation}
 S_{\mathrm{eff},i}=\sqrt{-2\ln\!\big(I_1(P_i)/I_0(P_i)\big)}.
 \label{eq:circ_std}
\end{equation}

The array measures $\tilde z_i=A_i+n_{z,i}+f_i$ and de-rotates it using the AHRS estimate: $z_i=\tilde z_i-\hat f_i$. With $\tilde{\mathbf d}_i=[\mathbf d_i-\hat{\mathbf d}_i]_{1:2}$ and its line-of-sight perpendicular component $\tilde d_i^{\perp}$, the first-order error relative to the bearing $\hat A_i$ predicted from $\hat{\mathbf p}_i=\mathbf p_i+[\hat{\mathbf d}_i]_{1:2}$ is
\begin{equation}
 z_i-\hat A_i\approx n_{z,i}+(f_i-\hat f_i)+\frac{\tilde d_i^{\perp}}{r_i}.
 \label{eq:bearing_error}
\end{equation}
\section{Proposed Wind-Aware Framework}
\label{sec:proposed}

This section carries the estimated drift and attitude uncertainties through bearing fusion, diversity monitoring and formation repositioning.

\subsection{Ensemble Hybrid EKF-LSTM Drift Compensation}

Each \ac{UAV} applies the Stage-1 \ac{EKFf} of \cite{javed2026joint} to drift and drift-rate state $\mathbf s_i=[\mathbf d_i^{\mathsf T},\dot{\mathbf d}_i^{\mathsf T}]^{\mathsf T}$. Define $\mathbf F=\left[\begin{smallmatrix}\mathbf I_3&T_s\mathbf I_3\\\mathbf 0&\mathbf A_y\end{smallmatrix}\right]$, $\mathbf B_w=[\mathbf 0;\mathbf B_y]$, and $\mathbf B_h=[T_s\mathbf I_3;\mathbf 0]$, where $\mathbf I_3$ is the $3\times3$ identity matrix. With $\hat{\mathbf s}_i$ the updated estimate, the predicted state $\mathbf s_i^-$ is
\begin{equation}
 \mathbf s_i^-[k+1]=\mathbf F\hat{\mathbf s}_i[k]+\mathbf B_w\mathbf w_i[k]+\mathbf B_h\mathbf u_i[k].
 \label{eq:ekf_predict}
\end{equation}
The gust $\mathbf w_i$ used here, in \eqref{eq:turbulence_intensity} and in the \ac{LSTM} features is assumed to be measured onboard. The update fuses \ac{GPS} position and inertial measurements using the process and measurement noise covariances $\mathbf Q$ and $\mathbf R_{\mathrm m}$. The estimation residual $\mathbf Z_i=\mathbf s_i-\hat{\mathbf s}_i$ captures model mismatch.

An LSTM predicts this residual from the last $T_L$ samples of the normalized 15-dimensional feature vector containing the EKF state, GPS and inertial innovations, and gusts. An ensemble of $E$ independently trained members provides the residual mean $\bar{\mathbf Z}_i$ and component-wise spread $\mathbf S_{Z,i}$.

\subsection{Turbulence-Scheduled Fusion Gain}

The LSTM correction uses a gain $k_f$ scheduled by local turbulence intensity $J_i$ over $T_J$ steps:
\begin{equation}
 J_i[k]=\frac{1}{T_J}\sum_{k'=k-T_J+1}^{k}\big(w_{u,i}^2[k']+w_{v,i}^2[k']\big),
 \label{eq:turbulence_intensity}
\end{equation}
which gives the compensated state
\begin{equation}
 \tilde{\mathbf s}_i[k]=\hat{\mathbf s}_i[k]+k_f\big(J_i[k]\big)\bar{\mathbf Z}_i[k].
 \label{eq:hybrid}
\end{equation}
Training intensities are divided into $N_B$ quantile bins. Each bin's gain minimizes validation \ac{RMSE} over $\mathcal G=\{0,0.05,\ldots,1.5\}$, and linear interpolation gives $k_f(J)$ between bin centres.

\subsection{Calibrated Uncertainty and Per-UAV Bearing Standard Deviation}

The compensated per-axis horizontal-position variance is modelled using non-negative coefficients $m_0,m_1,m_2$:
\begin{equation}
 \sigma_{\mathrm{pos},i}^2=m_0+m_1J_i+m_2S_{\mathrm{ens},i}^2,
 \label{eq:sigma_pos}
\end{equation}
where $S_{\mathrm{ens},i}^2=\frac12\sum_{l=1}^{2}\big(k_f(J_i)S_{Z,i,l}\big)^2$ is the scaled ensemble variance over the two horizontal position components $l$.
The attitude-error variance is $S_{\mathrm{att},i}^2=m_3+m_4C_i$, where $C_i$ is the moving mean of squared AHRS changes. All coefficients are non-negative and fitted by least squares on held-out trajectories. Using the range $\hat r_i=\|\hat{\mathbf x}-\hat{\mathbf p}_i\|$ to the latest target estimate $\hat{\mathbf x}$, the wind-induced and total bearing standard deviations, in radians, become
\begin{equation}
 S_{\mathrm{wind},i}=\sqrt{\Big(\frac{\sigma_{\mathrm{pos},i}}{\hat r_i}\Big)^2\!+S_{\mathrm{att},i}^2},\ \,
 S_{\mathrm{tot},i}=\sqrt{S_{\mathrm{eff},i}^2+S_{\mathrm{wind},i}^2}.
 \label{eq:sigma_tot}
\end{equation}

\subsection{Uncertainty-Weighted P-SOMP Tracking}

The \ac{PSOMP} tracker, built on the greedy pursuit of \cite{tropp2006somp}, estimates constant-velocity state $\mathbf X=[\mathbf x^{\mathsf T},\mathbf v^{\mathsf T}]^{\mathsf T}$ from $L_s$ snapshots. For snapshot $j$, taken $t_j$ seconds before the current step with estimated position $\hat{\mathbf p}_{ij}$ of \ac{UAV} $i$, the predicted bearing is
\begin{equation}
 A_{ij}(\mathbf X)=\operatorname{atan2}\!\big(x_2-v_2t_j-\hat p_{ij,2},\,x_1-v_1t_j-\hat p_{ij,1}\big),
 \label{eq:psomp_model}
\end{equation}
and each measurement $z_{ij}$ receives the fusion weight $W_{ij}=S_{\mathrm{tot},ij}^{-2}$ from \eqref{eq:sigma_tot}. A coarse-to-fine search of the weighted score $\sum_{j,i}W_{ij}\cos(A_{ij}(\mathbf X)-z_{ij})$ initializes Gauss--Newton iterations. With the wrapped residual $e_{ij}=A_{ij}(\mathbf X)-z_{ij}$, the Huber loss $\mathcal L$ with threshold $e_H$ \cite{huber1964robust}, the predicted velocity $\mathbf v_p$ with prior information $\mathbf W_v$, and the chi-square-gated quadratic information $\mathcal M$ of the snapshots that left the window, they minimize
\begin{equation}
 \mathcal J(\mathbf X)=\sum_{j=1}^{L_s}\sum_{i=1}^{N}W_{ij}\mathcal L\big(e_{ij}(\mathbf X)\big)
 +\|\mathbf v-\mathbf v_p\|_{\mathbf W_v}^2+\mathcal M(\mathbf X).
 \label{eq:psomp_cost}
\end{equation}
The minimizer is the estimate $\hat{\mathbf X}=[\hat{\mathbf x}^{\mathsf T},\hat{\mathbf v}^{\mathsf T}]^{\mathsf T}$, and the inverse Hessian there gives its covariance $\mathbf P_X$.

\subsection{Effective Angle Diversity and Wind-Aware Trigger}

Let $i^-$ and $i^+$ bound the largest bearing gap. The effective diversity discounts the estimated span by the uncertainty of these two \acp{UAV}, with $S_{\mathrm{tot}}$ in degrees, through the confidence factor $M_D$:
\begin{equation}
 D_{\mathrm{eff}}[k]=\max\big\{D[k]-M_D(S_{\mathrm{tot},i^-}[k]+S_{\mathrm{tot},i^+}[k]),\,0\big\}.
 \label{eq:deff}
\end{equation} The emergency, reactive, persistence and predictive trigger rules are applied to $D_{\mathrm{eff}}$ instead of $D$, with the predictive forecast reduced by the current wind margin $D-D_{\mathrm{eff}}$, so a cycle can start before $D_{\mathrm{eff}}$ reaches $D_{\mathrm{th}}$; a cycle ends once $D_{\mathrm{eff}}$ exceeds $D_{\mathrm{opt}}$ and settles, or on time-out. Between cycles the \acp{UAV} hold their formation offsets $\mathbf b_i$ about their centroid $\bar{\mathbf c}$ with velocity $k_c\hat{\mathbf v}+k_s(\bar{\mathbf c}+\mathbf b_i-\mathbf p_i)$, with follow gain $k_c$ and shape gain $k_s$.

\subsection{Wind-Aware MPC-MAPPO Repositioning}

During repositioning, \ac{MPCtrl}-\ac{MAPPO} \cite{yu2022mappo,schulman2017ppo} uses centralized training and decentralized execution. Each \ac{UAV} observes a 12-dimensional vector; the critic receives angularly ranked swarm observations. The shared reward encourages capped diversity and progress while penalizing speed above $v_{\max}$, error from the standoff radius $R_s$, and unsafe separation.

At each step of a cycle, the candidate set $\mathcal C$, indexed by $c$, holds the policy mean, $16$ perturbations of it, and $36$ formation templates (arcs around the target heading). All candidates are rolled out for $H_p$ steps in the transition model of the policy. A hold score $\mathcal F_c^{\mathrm{hold}}$ forecasts the formation over $t\in\mathcal T=\{3,6,\ldots,150\}$~s after the cycle, when the \ac{UAV} positions relative to the target drift by $-(1-k_c)t\hat{\mathbf v}$. With the forecast ranges $r_{c,i}(t)$ and the predicted standard deviations $S_{\mathrm{pred},i}(t)=\sqrt{(\sigma_{\mathrm{pos},i}/r_{c,i}(t))^2+S_{\mathrm{att},i}^2+S_{\mathrm{eff},i}^2}$, which give the forecast $D_{\mathrm{eff},c}(t)$ through \eqref{eq:deff},
\begin{equation}
 \mathcal F_c^{\mathrm{hold}}=\frac{1}{|\mathcal T|}\sum_{t\in\mathcal T}\frac{\min\{D_{\mathrm{eff},c}(t),D_{\mathrm{cap}}\}}{D_{\mathrm{opt}}}.
 \label{eq:hold_score}
\end{equation}
With the reward $\mathcal R_{c,l}$ of candidate $c$ at rollout step $l$, the critic input $\mathbf o_{c,H_p}$ at the end of the rollout, the critic value function $\mathcal V(\cdot)$, the discount $y_d$ and the weights $w_V,w_{\mathrm{hold}}$, each candidate is scored by
\begin{equation}
 \mathcal F_c=\sum_{l=1}^{H_p}y_d^{l-1}\mathcal R_{c,l}+y_d^{H_p}w_V\mathcal V(\mathbf o_{c,H_p})
 +w_{\mathrm{hold}}\mathcal F_c^{\mathrm{hold}}.
 \label{eq:mpc_score}
\end{equation} A candidate is feasible if its minimum pairwise distance along the rollout exceeds $1.5d_{\mathrm{sep}}+k_m\max_i\sigma_{\mathrm{pos},i}$ with minimum separation $d_{\mathrm{sep}}$ and inflation factor $k_m$, and the first action of the best feasible candidate is applied. The wind-unaware \ac{MPCtrl}-\ac{MAPPO} baseline uses the span $D$ in \eqref{eq:hold_score} and no inflation.

\section{Simulation Results}
\label{sec:results}

\subsection{Setup}

The swarm starts on a ring around the moving target, and Table~\ref{tab:sim_params} lists the simulation parameters. The \ac{LSTM} ensemble is trained on trajectories with uniformly distributed altitudes, the scheduled gains are fitted on a separate validation trajectory, and the uncertainty is calibrated on held-out trajectories. The \ac{MAPPO} policy is trained before evaluation.

\begin{table}[!t]
\caption{Simulation Parameters}
\label{tab:sim_params}
\centering
\scriptsize
\renewcommand{\arraystretch}{1.1}
\setlength{\tabcolsep}{3pt}
\newcolumntype{P}[1]{>{\raggedright\arraybackslash}p{#1\columnwidth}}
\begin{tabular}{@{}P{0.26}P{0.21}P{0.25}P{0.20}@{}}
\toprule
Parameter & Value & Parameter & Value \\
\midrule
UAVs $N$ & 8 & Mission $T$ & 700 s \\
UAV altitudes $h_i$ & \multicolumn{3}{l@{}}{\{100, 85, 130, 95, 140, 110, 80, 120\} m} \\
Slot $T_s$ & 0.2 s & Train.\ altitudes & 80--140 m \\
Target start $\mathbf x[0]$ & (110, 40) m & Target velocity $\mathbf v$ & (9.06, 4.23) m/s \\
Reference wind $W_{20}$ & 45 m/s & Airspeed $V_a$ & 15 m/s \\
Reference span $b_v$ & 3 m & GPS noise (h/v) & 2.5 / 3.5 m \\
Bearing std $S_0$ & 0.7\textdegree & $K_{\mathrm{LOS}}$ / $K_{\min}$ & 14 / 1.2 \\
Floor $P_{\min}$ & 5 & Weights $Q_r$ / $Q_D$ & 0.05 / 0.6 \\
$D_{\mathrm{opt}}$ / $D_{\mathrm{th}}$ / $D_{\mathrm{cap}}$ & 120 / 40 / 240\textdegree & Initial diversity & 125\textdegree \\
$T_{xy}$ / $T_z$ & 0.5 / 0.4 s & Position decay $q_d$ & 0.003 s$^{-1}$ \\
Hold gain $k_h$ & 0.5 & Gains $k_x,k_y,k_z$ & 0.55, 0.75, 0.35 \\
AHRS noise $S_{\mathrm{AHRS}}$ & 0.2\textdegree & AHRS lag $y_L$ & 0.5 \\
Ensemble size $E$ & 3 & LSTM units / $T_L$ & 64 / 40 \\
Train / val. / held-out & 15 / 1 / 12 & $N_B$ / $T_J$ & 3 / 25 \\
P-SOMP window $L_s$ & 50 & Huber threshold $e_H$ & 2.5\textdegree \\
Confidence $M_D$ & 2 & Standoff radius $R_s$ & 70 m \\
Horizon $H_p$ & 25 & Discount $y_d$ & 0.95 \\
Follow gain $k_c$ & 0.9 & Shape gain $k_s$ & 0.2 \\
Separation $d_{\mathrm{sep}}$ & 2 m & Inflation $k_m$ & 1 \\
Max.\ speed $v_{\max}$ & 20 m/s & Realizations & 5 \\
MAPPO training & \multicolumn{3}{l@{}}{200 iterations, 8 episodes, 150 steps} \\
Sweep $W_{20}$ & \multicolumn{3}{l@{}}{\{20, 30, 45, 60\} m/s} \\
\bottomrule
\end{tabular}
\end{table}

Five \ac{PSOMP} pipelines share the measurements and differ only in positions and weights: \emph{Oracle} (true positions and attitude), \emph{GPS}, \emph{Stage-1 EKF}, \emph{Hybrid \ac{EKFf}-LSTM} (equal weights) and \emph{Proposed} (weights of \eqref{eq:sigma_tot}). The \emph{GPS baseline} is a closed loop driven by the \ac{GPS} pipeline, the nominal trigger and the wind-unaware \ac{MPCtrl}-\ac{MAPPO}. Runs on the same wind share the sensing noise, and energy follows \cite{zeng2019energy}.

\begin{figure*}[!t]
 \centering
 \subfloat[Bearing bias per \acs{UAV}]{\includegraphics[width=0.24\textwidth,height=0.185\textwidth,keepaspectratio]{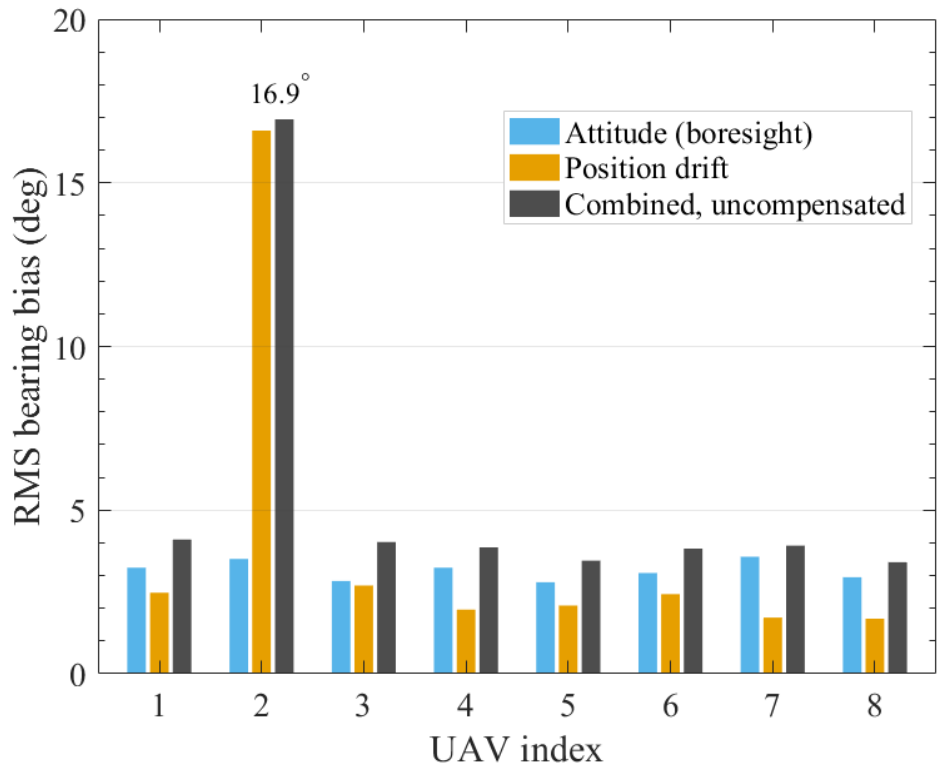}\label{fig:bias}}\hfill
 \subfloat[Held-out drift compensation]{\includegraphics[width=0.24\textwidth,height=0.185\textwidth,keepaspectratio]{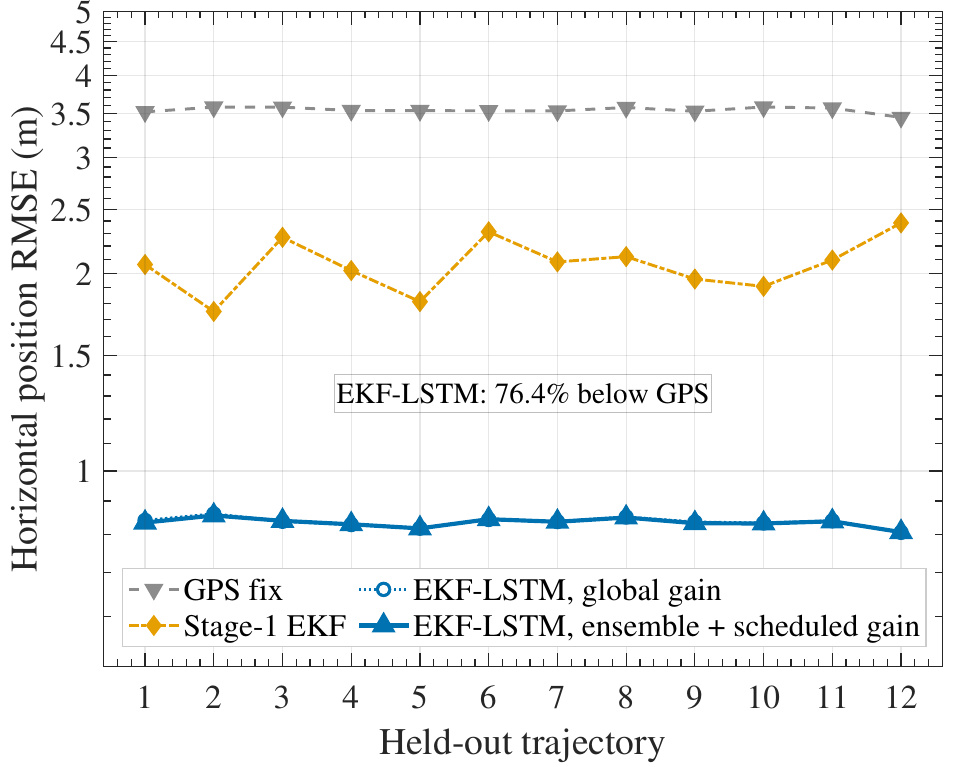}\label{fig:gen}}\hfill
 \subfloat[Uncertainty calibration]{\includegraphics[width=0.24\textwidth,height=0.185\textwidth,keepaspectratio]{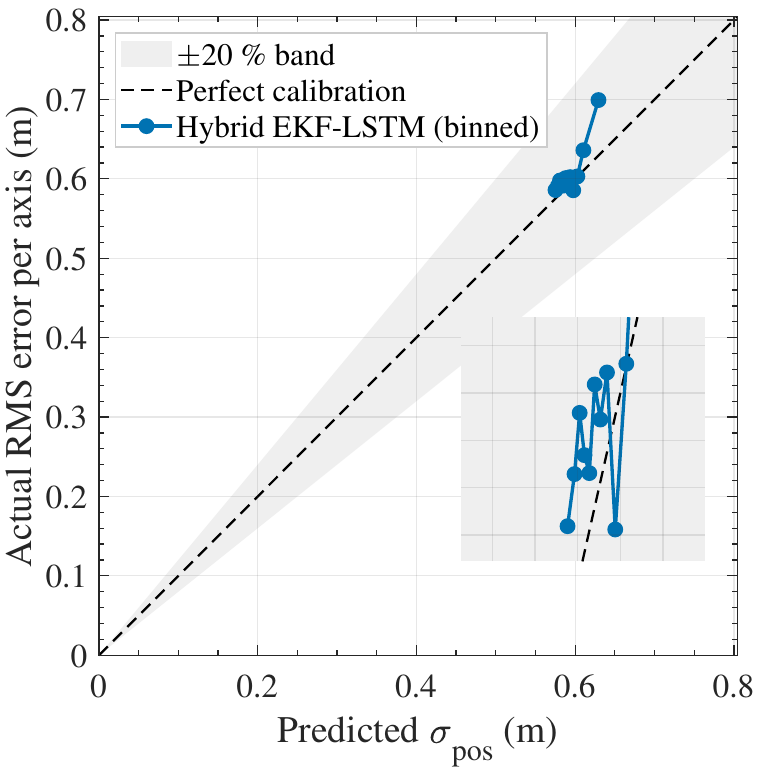}\label{fig:calib}}\hfill
 \subfloat[Localization error \acs{CDF}]{\includegraphics[width=0.24\textwidth,height=0.185\textwidth,keepaspectratio]{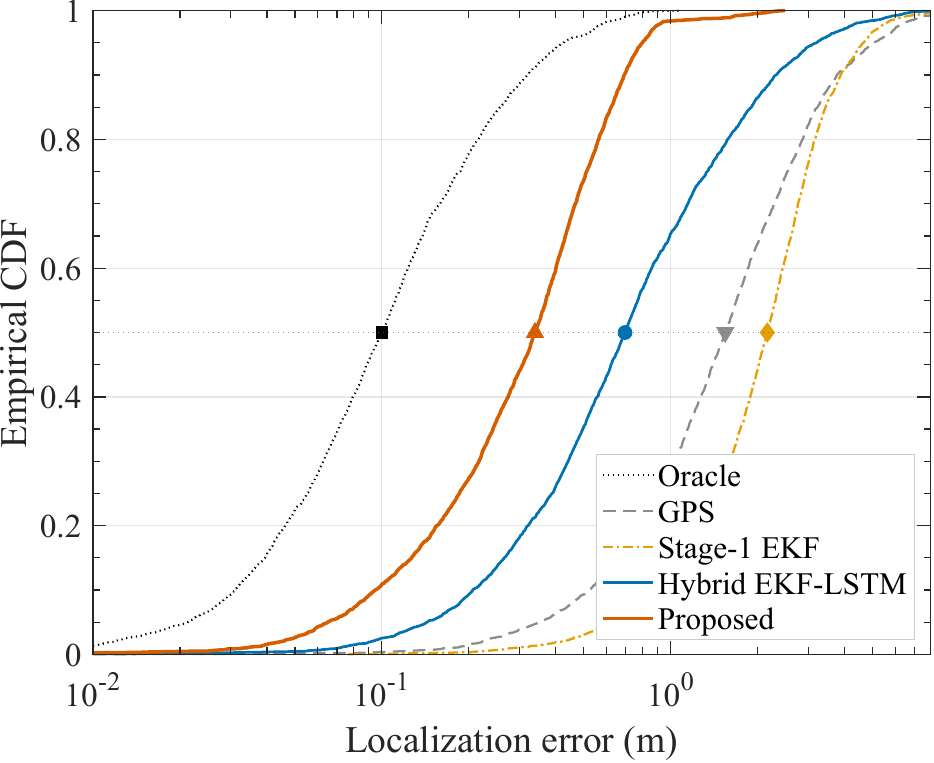}\label{fig:error_cdf}}
 \caption{Wind effect, compensation and localization accuracy: (a) per-\acs{UAV} bearing bias; (b) drift compensation on held-out trajectories; (c) reliability of the calibrated position uncertainty; (d) cumulative distribution function (CDF) of the localization error of the five pipelines (markers: medians).}
 \label{fig:cluster1}
\end{figure*}

\subsection{Wind Heterogeneity and Bearing Bias}

As in \cite{javed2026joint}, unit-density driving noise scales \eqref{eq:dryden_params} by $1/\sqrt{\pi}$ (effective $W_{20}/\sqrt{\pi}=25.4$~m/s). The realized longitudinal gust standard deviation ranges from $3.58$ to $4.84$~m/s, while \ac{RMS} drift ranges from $5.35$ to $6.96$~m. Since $S_u$ changes by only $7.7\%$ across the simulated altitude range, most of this spread is caused by spatially decorrelated gusts rather than altitude scaling alone. Fig.~\ref{fig:bias} separates the resulting bearing error into attitude and position components. The attitude contribution stays between $2.8$ and $3.5^\circ$ \ac{RMS}; the position-drift contribution is $1.6$--$2.6^\circ$ for seven vehicles but $16.6^\circ$ for \ac{UAV}~2 ($16.9^\circ$ combined), an outlier consistent with the $1/r_i$ factor in \eqref{eq:bearing_error} at short target range. Hence a common correction or equal weighting cannot serve all swarm members equally well.

\subsection{Drift Compensation and Uncertainty Calibration}

Fig.~\ref{fig:gen} evaluates generalization on $12$ held-out trajectories with unseen wind realizations and altitudes. Mean horizontal \ac{RMSE} is $3.54$~m for the \ac{GPS} fix, $2.06$~m for Stage-1 \ac{EKFf}, and $0.835$~m for the ensemble \ac{EKFf}-\ac{LSTM}, a $76.4\%$ reduction from \ac{GPS}. The scheduled gain improves on the global gain $k_{f0}=1.05$, a single value used at all intensities, in $8$ trajectories, but by at most $0.006$~m, so the two \ac{EKFf}-\ac{LSTM} curves overlap. The fitted variance models are $\sigma_{\mathrm{pos}}^2=0.326+0.0004J+0.290S_{\mathrm{ens}}^2$~m$^2$ and $S_{\mathrm{att}}^2=0.584+0.162C$~deg$^2$. Since $m_0$ dominates, the predicted $\sigma_{\mathrm{pos}}$ stays within $0.57$--$0.63$~m, and the binned errors remain inside the $\pm20\%$ band (Fig.~\ref{fig:calib}), supporting these estimates as fusion confidence measures.

\subsection{Localization Accuracy}

\begin{figure*}[!t]
 \centering
 \subfloat[Estimator consistency]{\includegraphics[width=0.24\textwidth,height=0.185\textwidth,keepaspectratio]{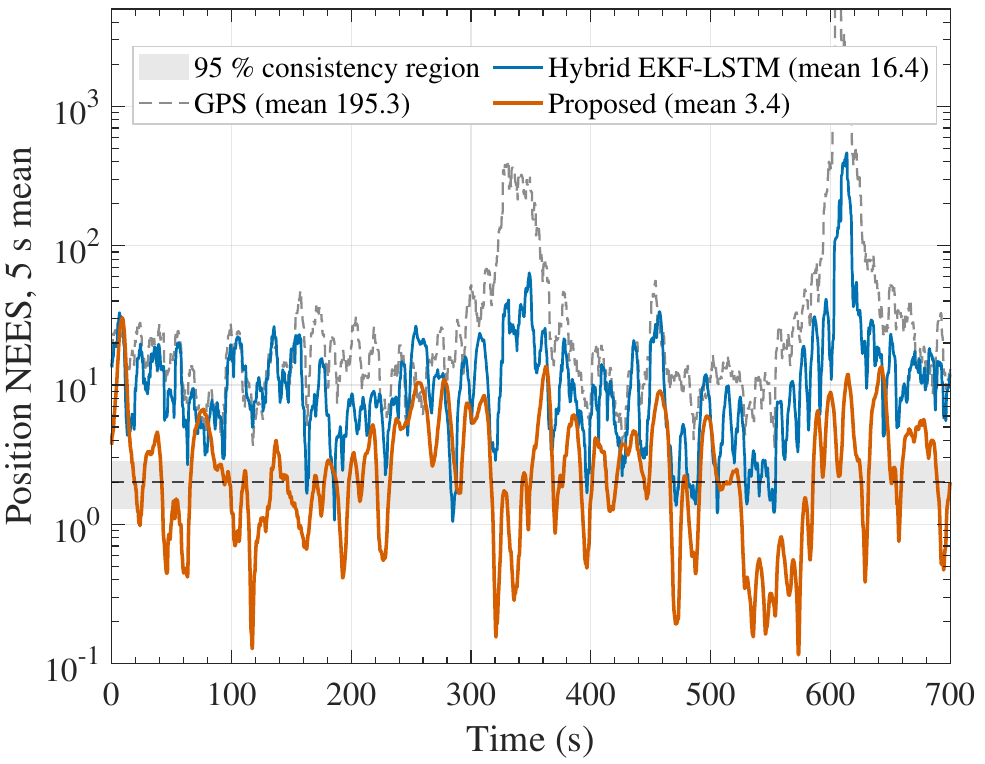}\label{fig:nees}}\hfill
 \subfloat[Angle diversity]{\includegraphics[width=0.24\textwidth,height=0.185\textwidth,keepaspectratio]{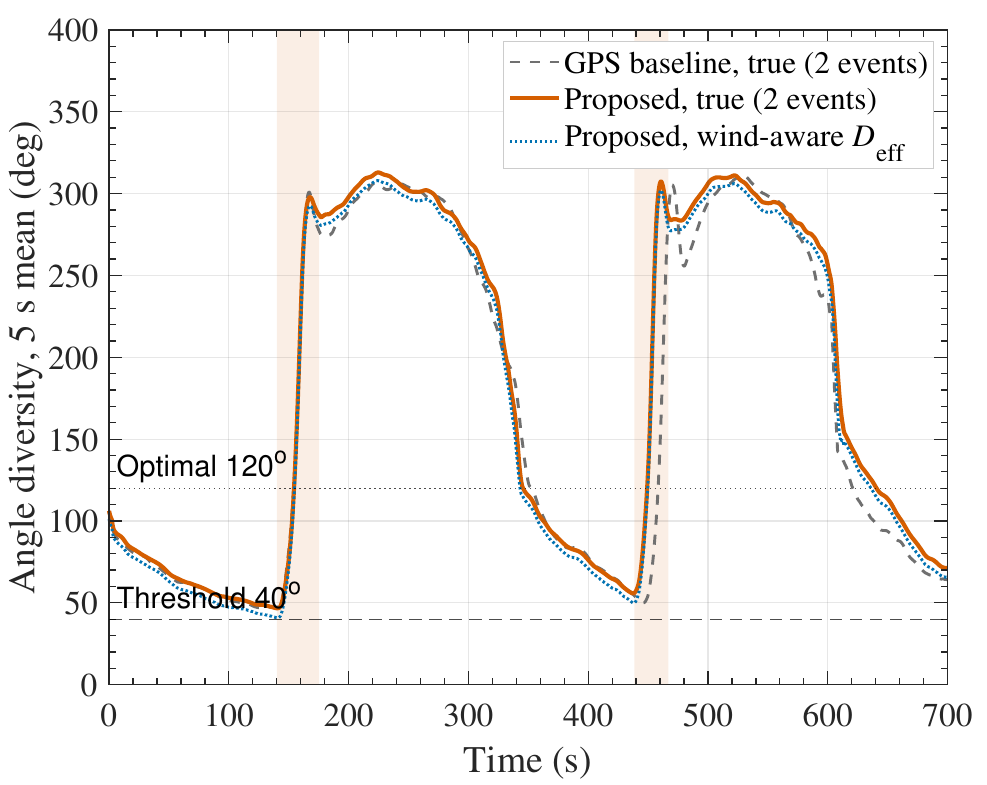}\label{fig:div}}\hfill
 \subfloat[Ablation]{\includegraphics[width=0.24\textwidth,height=0.185\textwidth,keepaspectratio]{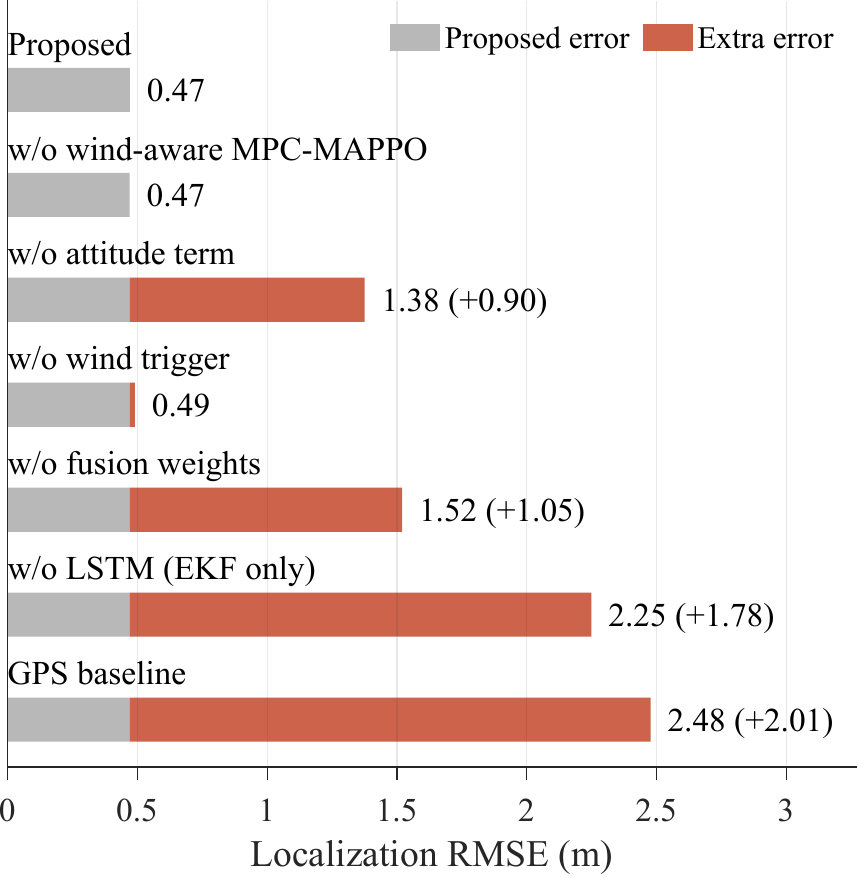}\label{fig:ablation}}\hfill
 \subfloat[Wind-intensity sweep]{\includegraphics[width=0.24\textwidth,height=0.185\textwidth,keepaspectratio]{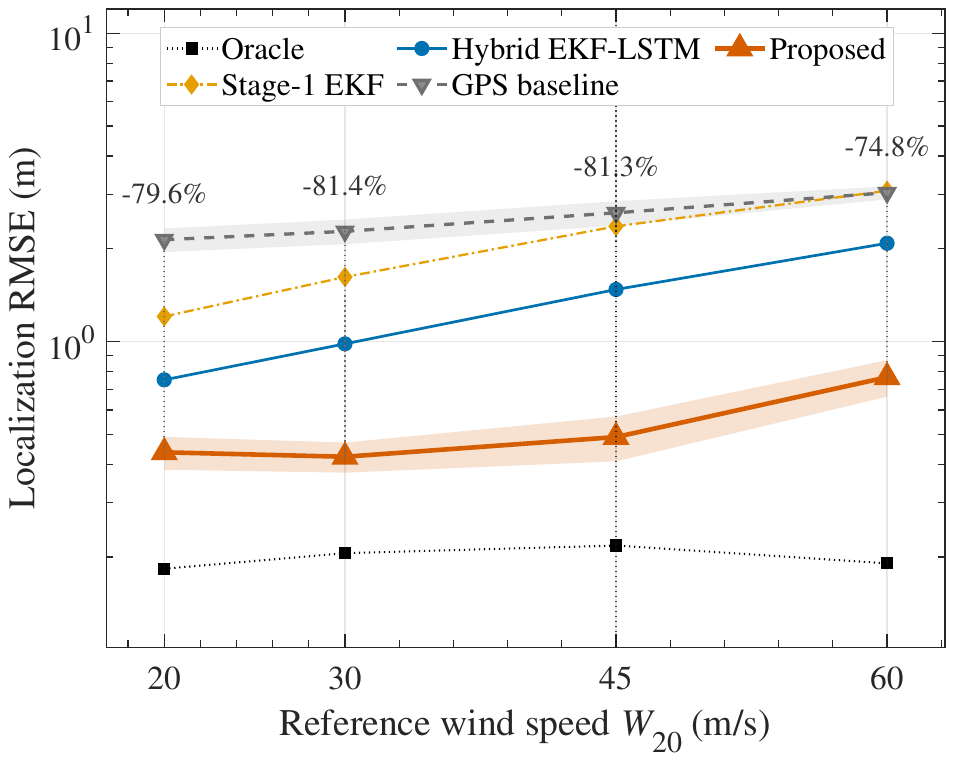}\label{fig:sweep}}
 \caption{Consistency and closed-loop performance: (a) \acs{NEES} against the $95\%$ chi-square region; (b) angle diversity of the proposed system and the \acs{GPS} baseline (shaded: repositioning cycles); (c) ablation of framework components; (d) \acs{RMSE} versus wind intensity over five realizations.}
 \label{fig:cluster2}
\end{figure*}

Fig.~\ref{fig:error_cdf} compares all five pipelines using identical measurements, isolating the effect of position estimates and fusion weights. The \ac{GPS} and Stage-1 \ac{EKFf} pipelines yield $2.49$ and $2.65$~m \ac{RMSE}; in this run the Stage-1 \ac{EKFf} is worse than \ac{GPS} despite its lower position error, likely because its slowly varying lag errors bias consecutive snapshots coherently instead of averaging out. Equal-weight hybrid fusion reduces the error to $1.52$~m, and the proposed weights to $0.47$~m, against $0.20$~m for the Oracle; the proposed pipeline outperforms the \ac{GPS} pipeline at $94.3\%$ of time steps. Fig.~\ref{fig:nees} assesses whether the reported covariance reflects the actual error. The mean \ac{NEES}, for which $2$ is the consistent reference, decreases from $195.3$ for \ac{GPS} and $16.4$ for the hybrid \ac{EKFf}-\ac{LSTM} to $3.4$ for the proposed method (Oracle: $1.5$), so uncertainty weighting improves both accuracy and consistency. Fed with the same compensated inputs, other localizers are less accurate than \ac{PSOMP}: factor-graph optimization and the \ac{UKFf} reach $0.53$~m, a constant-velocity \ac{EKFf} $0.71$~m, simultaneous orthogonal matching pursuit \cite{tropp2006somp} $1.36$~m, and (weighted) least squares $2.91$~m.

\subsection{System Comparison, Ablation and Wind Sweep}

In closed loop, the proposed system reaches $0.47$~m \ac{RMSE} against $2.48$~m for the \ac{GPS} baseline, with the same two repositioning events, a higher mean true diversity ($180.7^\circ$ versus $172.6^\circ$, Fig.~\ref{fig:div}) and slightly lower energy ($734.4$ versus $737.0$~kJ). In the ablation of Fig.~\ref{fig:ablation}, where every case uses two events, the \ac{RMSE} rises to $2.25$~m without the \ac{LSTM} (EKF only), $1.52$~m without fusion weights and $1.38$~m without the attitude term. The wind trigger and the wind-aware \ac{MPCtrl}-\ac{MAPPO} matter little in this mission ($0.49$ and $0.47$~m without them) because the diversity in Fig.~\ref{fig:div} stays above $D_{\mathrm{th}}$ and both events start before it is reached, so their benefit should be assessed in more restrictive geometries. Using \ac{MPCtrl} or \ac{MAPPO} alone needs four events and gives $0.49$ or $0.65$~m \ac{RMSE}, lowers the mean true diversity to $156.2^\circ$ or $131.8^\circ$, and raises the energy to $738.8$ or $743.4$~kJ.

Fig.~\ref{fig:sweep} tests four reference wind speeds over five realizations each. The proposed \ac{RMSE} is $0.44$, $0.42$, $0.49$ and $0.77$~m for $W_{20}=20$, $30$, $45$ and $60$~m/s, against $2.14$, $2.28$, $2.62$ and $3.04$~m for the \ac{GPS} baseline, i.e., mean-\ac{RMSE} reductions of $79.6$, $81.4$, $81.3$ and $74.8\%$ (from unrounded values). Although the error grows at the strongest wind, the reduction stays above $70.8\%$ for every realization.

\section{Conclusion}
\label{sec:conclusion}

Spatially heterogeneous turbulence gives each \ac{UAV} a distinct drift and attitude error, and therefore a distinct bearing bias that the swarm cannot average out. This paper addressed the problem by compensating each vehicle's drift with an ensemble \ac{EKFf}-\ac{LSTM} and carrying its calibrated position and attitude uncertainty into the \ac{PSOMP} fusion weights and the effective angle diversity. The proposed framework substantially reduced the localization \ac{RMSE} relative to a \ac{GPS}-based swarm in the same wind, improved estimator consistency, and maintained this reduction across all tested wind speeds. The ablation study showed that the gain comes mainly from drift compensation, the uncertainty weights and the attitude term. In the tested scenarios the angle diversity remained above the repositioning threshold, so the wind-aware trigger and controller seldom acted. Future work will evaluate them in more demanding geometries, such as manoeuvring targets and sparse formations, where diversity falls below the threshold.

\balance
\bibliographystyle{IEEEtran}
\bibliography{ref}

\end{document}